# 2.5D registration for functional ultrasound brain–computer interfaces: a novel, computationally feasible approach towards reliable and consistent functional recording

**Omer Shalev[1]*, Yuval Tamir[1] & Omri Ben Zion[2]**

[1] Emphron Labs
[2] Independent researcher
* Corresponding author: Omer Shalev

*Objective.* A brain–computer interface based on functional ultrasound must record the same patch of cortex in every session. Through the intact skull the brain cannot be seen and the imaging plane is only a few millimetres thick, so a probe put back slightly off records a different slice. Matching skull echoes to the participant's CT can locate the probe, but for a single scan the match has many nearly equal maxima. *Approach.* We present a 2.5D registration, in which one probe position is fitted to several scans taken at known moves of the probe. One adult wore a personalized helmet whose cradle slides and rolls a phased array in fixed steps, and two rasters of 28 positions were recorded on a clinical scanner, with the helmet taken off and refitted between them. *Main results.* The sequence fit was markedly more reliable than a single-scan fit: searches started from different positions converged on one place far more often, and the fitted position predicted scans left out of the fit almost as well as those it was fitted to. Started blind within a centimetre of the planned seat, nearly all starts ended at one position once six to eleven scans were in the fit, whereas those of a single scan ended about a centimetre apart. The fits of the two rasters agreed to about 1 mm and 1°. We show the fit is computationally feasible in real time: a tailored gradient-descent algorithm reached the same result on a mid-tier GPU. The experiment provided no independent measurement of the true position and no functional recording. *Significance.* Known relative motion, which a simple mechanical cradle supplies, makes CT registration of a thin transcranial imaging plane dependable, and cheap enough to be run before every session to bring the probe back to the same plane.

## 1. Introduction

A brain–computer interface has to read the same patch of cortex day after day. Functional ultrasound is a candidate signal for such an interface. In monkeys, movement intentions were decoded from single trials[1], and a closed-loop interface worked with a decoder trained on an earlier session[2]. A decoder can be carried from one session to the next only if the same plane is imaged again. Those recordings were made through an opening in the skull, where the vessels of the cortex appear in the image and the plane of one day can be compared with that of another. An interface through the intact skull[3] has no such view. The probe is taken off after every session and put back before the next, and nothing on the outside of the head shows which slice of the brain lies under it. The slice is thin: the plane is a few millimetres thick, and a structure such as Heschl's gyrus can be moved in or out of it by a shift of that size. Before each recording the system must therefore answer a prior question: where in the head is the plane, and is it where it was last time?

In humans, too, functional ultrasound has so far avoided much of this question by imaging through an opening. Imbault and colleagues imaged task responses in cortex exposed during surgery[4]. Rabut and colleagues recorded through a sonolucent cranial implant[5], and Soloukey and colleagues used a personalized helmet over an implanted acoustic window[6]. Through intact bone, Demené and colleagues mapped deep vessels by tracking injected microbubbles[7] and Vienneau and colleagues detected breath-hold reactivity without contrast[8]. In our own listening experiment (Tamir, Shalev, Bashtovoi, Ben Zion and Byram, unpublished) a helmet printed from the participant's MRI held the probe over the left temple, and the pose of the probe was estimated afterwards by matching skull echoes to the participant's CT. The fitted pose lay about 5 mm from the planned seat. The match constrained the position along the beam and along the array to a few millimetres, but left the position across the image plane uncertain by a comparable amount, and a second pose 3.5 mm out of plane fitted nearly as well. That was enough to prevent us from assigning the response to an anatomical area.

The difficulty is not specific to that experiment. A helmet reproduces a planned seat only to within its fit on the day, the compression of scalp and hair, and its printing tolerances, and the first two change every time it is put on. The image itself must then say where the probe is. A two-dimensional sector seen through bone carries little information for this purpose. The near skull lies in the first centimetre, where the image is poorest. The far skull is a smooth surface, and many poses of the probe place a predicted surface on the measured one about equally well. A search over six degrees of freedom with one image is free to trade a shift across the plane against a tilt.

A mechanical cradle offers a way to remove that freedom. If the helmet carries the probe on a mount that slides and rolls in fixed steps, the operator can take several scans in a few minutes, and the moves between them are known from the mount. One position of the mount on the head must then explain all of the scans. The fit has the same six unknowns as before but many more conditions to satisfy, so fewer wrong poses survive. We call this a 2.5D registration: each scan is still a plane, but the planes are tied together in three dimensions. The question we ask is whether a short sequence of scans with known moves locates the probe where a single scan does not, and whether it can do so cheaply enough to be run before every recording.

We examined two rasters of 28 cradle positions recorded in one adult with a clinical scanner, with the helmet taken off and refitted between them. We compared single-scan and sequence fits by how often independent searches end at the same place and by how well the fitted position predicts scans that were not used. We asked how many scans, and how far apart, are needed when the fit starts from the planned seat alone. We tested whether the cradle moves could be dispensed with by letting each scan be placed on its own. Finally, because a registration that is run before every session has to be cheap, we made the match differentiable and asked whether gradient descent on a mid-range GPU reaches the position that a dense grid search finds on a large one. The study is a first step: it has one participant and one day, no independent measurement of the pose and no functional recording. Methods describes the helmet, the acquisition and the registration. The Supplementary Information gives the tests of the cradle model, the timing measurements, the full settings of every test and the numbers that the Results leave out.

## 2. Methods

### 2.1 Participant and prior imaging

One adult with an existing head CT and structural MRI took part. The CT was resampled to 1 mm voxels and supplied the skull used for registration. The MRI was aligned rigidly to the CT and was used only to display cortical areas in the registered image plane, as in our earlier study (Tamir et al., unpublished).

### 2.2 Helmet and cradle

A personalized 3D-printed helmet was fitted to the participant's head surface[6], as in our earlier study. Over the left temple the helmet carries a cradle that holds the probe against the scalp and has two movements. The probe sits in a disc that rotates in a frame about the beam axis of the probe, with a notch every 15°. The frame slides on the helmet along an arc 15 mm long that follows the scalp, with a detent every 5 mm (Fig. 1a). Seven notches and four detents give the 28 positions of a raster. The planned seat, named OG1, was chosen before the session from the participant's CT and MRI. Each recording session was filmed from the side so that the dialled cradle position could be checked afterwards (Fig. 1a).

### 2.3 Acquisition

Scans were recorded on a GE Venue Fit scanner with the M5Sc-D probe, a phased array of 80 elements at 0.27 mm pitch (aperture 21.6 mm). Each scan is one focused sector of 129 lines over 119.8°, transmitted at 2.18 MHz with a two-cycle pulse and three firings per line, to a depth of 151 mm with the focus at 136 mm. We used the scanner's channel data: complex baseband samples at 5.56 MHz, demodulated at 2.0 MHz, for every element and line. One scan was taken at each cradle position by a press on the scanner, about 10 s apart.

The operator stepped the cradle through a raster of 28 positions, four slide rows of seven rolls from −45° to +45°, starting on the lowest row and moving up the head in a snake (Fig. 1b). Two rasters were recorded on 12 December 2026, 25 minutes apart, at the same seat (12:40–12:44 and 13:09–13:11). Between them the helmet was taken off and fitted again, to test how robust the registration is to refitting the helmet at the same planned seat. In the first raster one position was recorded twice; the repeat was identified by image similarity ($r = 0.99$) and removed. Scanner settings were changed between the rasters, so the two are analysed separately and never pooled in one fit.

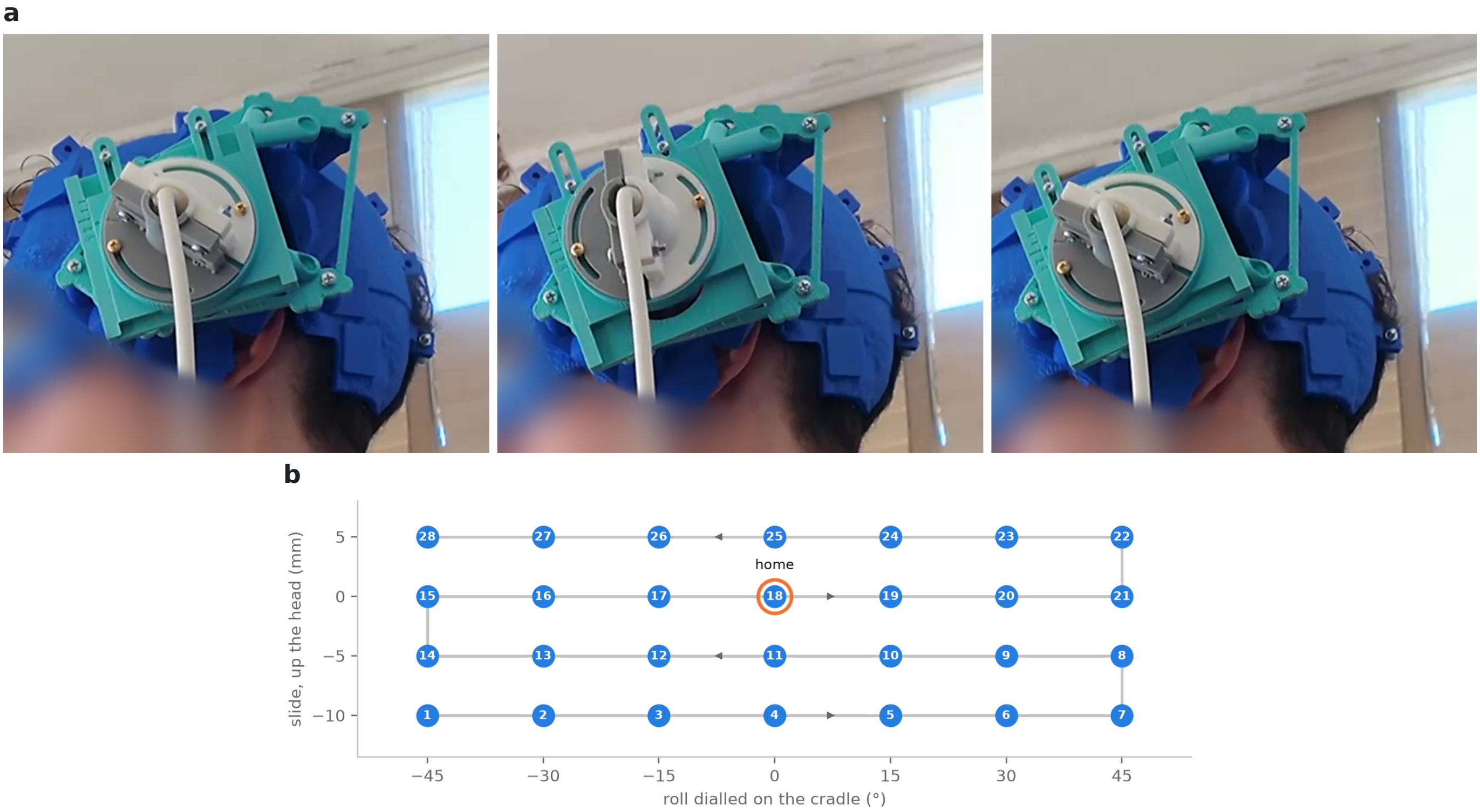

**Fig. 1 | Helmet, cradle and raster.** **a**, Stills from the side video at three positions of the cradle. The helmet (blue) carries the cradle (green) over the left temple. The disc holding the probe is rolled between the first two stills, and the frame is slid between the second and the third. The participant's face is blurred. **b**, The 28 positions of a raster in the order in which they were scanned, from the lowest row on the head to the highest: four slide rows, 5 mm apart, of seven rolls from −45° to +45°. The sequence fit has one unknown, the pose of the cradle at one reference position (home, orange ring); the move from the home to every other position is taken from the cradle.

## 2.4 Matching one scan to the CT

The match follows our earlier study (Tamir et al., unpublished). Each scan is beamformed by delay and sum at 1,540 m/s. Echo power is converted to decibels and averaged in 0.5 mm depth bins along each line. At each depth the median across lines is subtracted, and the image is scaled by its median absolute deviation, clipped to −1.5 to 6 and smoothed (s.d. 0.7 lines and 1.0 mm). We call the result the echo image (Fig. 2b).

For a trial pose of the probe, the CT is sampled along the same lines every 0.5 mm, taking the maximum of three samples at −2.5, 0 and +2.5 mm across the image plane. Bone is more than 500 HU. A predicted echo is placed where a line enters bone, provided that less than 3 mm of bone lies beyond the first layer crossed and less than 15 mm of bone lies in front of it in total (Fig. 2a). The prediction is smoothed (s.d. 0.7 lines and 1.5 mm). The score of the pose is the Pearson correlation r between the predicted and the measured image over all lines from 25 mm along the beam to the end of the image (Fig. 2c). Because the first 25 mm are excluded, the score rests on the far skull and the skull base and not on the bone under the probe.

A pose has six parameters. We report differences between poses as the distance between the centres of the probe face (mm) and the angle between the beam axes (°).

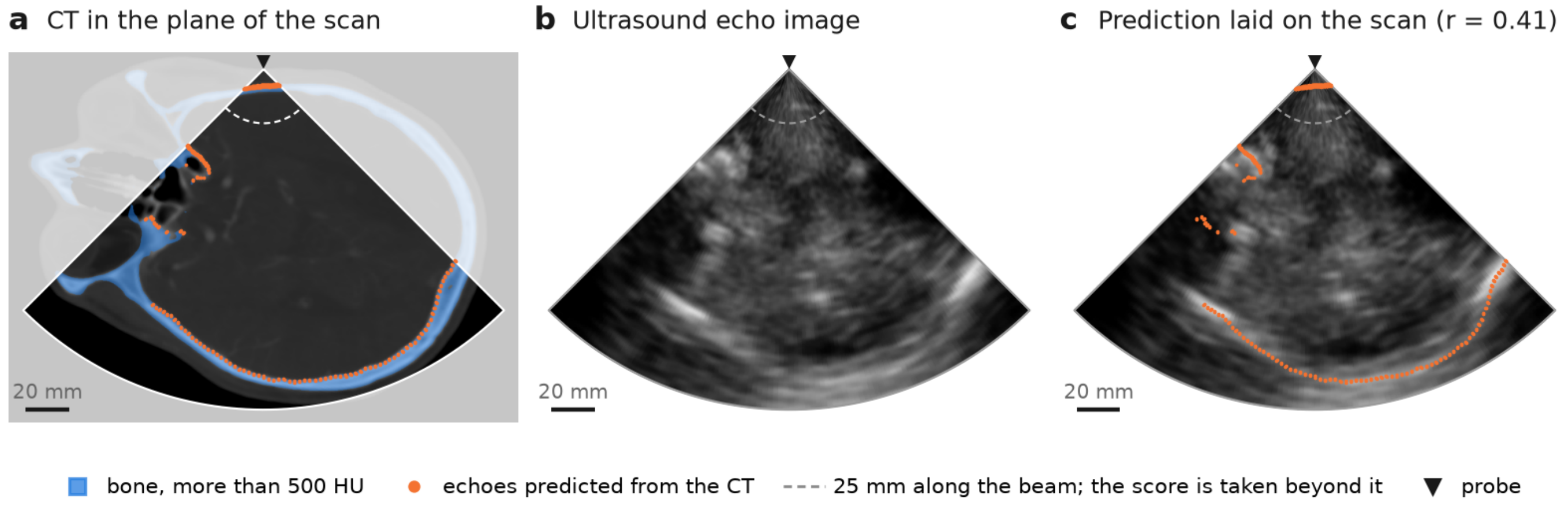

**Fig. 2 | One scan matched to the CT.** The scan taken at the home position in the first raster (scan 18), at the pose that the fit of all 28 scans gives it. **a**, The CT in the plane of the scan. The sector is the field of view of the scan; outside it the CT is drawn faint. Blue, bone: more than 500 HU in any of the three planes that are sampled. Orange, the echoes predicted from the CT, placed where a line of the scan enters bone. **b**, The echo image of the same scan, beamformed with the bent-path correction (section 2.7). **c**, The predicted echoes laid on the echo image. The score is r = 0.41 between the smoothed prediction and the echo image, the fourth highest of the 28 scans of this raster (0.21 to 0.42). It is taken beyond the dashed arc, 25 mm along the beam, so the echoes predicted for the bone under the probe do not count.

## 2.5 The sequence fit (2.5D)

Let the cradle position of scan k be known. The pose of scan k is the pose of the cradle at one reference position (roll 0 on the third row scanned), which we call the home, composed with the rigid move of the cradle from there to position k. The sequence score of a home is the mean of r over the scans of the sequence, each scored at its own pose. The fit has the six parameters of the home and no others.

The move between two positions follows from the mechanics of the cradle. Turning the disc by one notch rotates the probe by 15° about its beam axis, which passes through the centre of the probe face. Moving the frame by one detent carries the probe 5 mm along the arc over the scalp, and tilts it with the curve of the arc. The radius of the arc was taken as 130 mm, which makes the tilt 2.2° per detent. These values were fixed in advance of the analyses reported here. The moves were not measured on the bench. The radius of the arc and the direction of the slide on the head were chosen from these recordings, among a small set of candidates, by the sequence score, and the direction was the reverse of what we had assumed during the session (Supplementary Note 1). The model of the cradle is therefore not independent of the data, a point we return to in the Discussion.

## 2.6 Searches

Three kinds of search are compared.

*Grid.* All homes on a grid about the planned seat are scored: ±16 mm in 2 mm steps in the two directions on the scalp, tilts of ±6° in 3° steps, rolls of ±12° in 4° steps and both orientations of the array, 101,150 homes. This search has no starting point. It was used for the first analyses of the rasters and during the session.

*Step search.* From a starting home, each of the six parameters is moved by plus and minus one step, the best of the twelve neighbours is taken if it improves the score, and the step is halved when none does (2, 1, 0.5 and 0.25 mm or degrees, at most eight moves per step size).

*Gradient descent.* The prediction of section 2.4 is not differentiable: bone is a threshold and the depth conditions are switches. For the gradient we replace the threshold by a sigmoid of the CT value about 500 HU with a width of 200 HU, the entry into bone by the positive part of the difference of that sigmoid over 1 mm, and the two depth conditions by sigmoids of 0.5 mm width acting on a bone length computed with a sharper sigmoid (60 HU). The CT is sampled trilinearly, so the smoothed score has a gradient with respect to the six parameters of the home. We ascend it with Adam, with the parameters in millimetres and degrees: 120 steps of at most 0.08 and 80 of at most 0.02, or, where the start is far, 150 steps of at most 0.15, 60 of 0.05 and 40 of 0.02. Every result is reported with the original, unsmoothed score.

Unless stated otherwise, starts are the planned seat with the array in the orientation in which the probe was held, and the same seat displaced by 3 mm and 3° in random directions.

## 2.7 Skull correction

The CT also predicts the delays that the bone under the probe adds to each echo. We tested two corrections, both with bone at 3,000 m/s and soft tissue at 1,540 m/s. They are compared on single scans in Supplementary Table S2; the tests below use the bent-path correction where a correction is named.

The *straight-line* correction is the one used in our earlier study (Tamir et al., unpublished): for every image point and element, the length of bone on the straight line between them is converted to a delay.

The *bent-path* correction follows Lindsey and Smith[9] and Mozaffarzadeh and colleagues[10]. The skull under the probe is treated as one layer between an outer and an inner surface, both taken from the CT in the image plane. For each image point and each of 41 points along the aperture, the path from the aperture to the outer surface, through the layer and on to the image point is the one of least travel time, which is the path that obeys Snell's law at both surfaces. The delay is the difference between that time and the time in tissue alone. Paths that meet either surface beyond 97% of the critical angle, or that run sideways in the layer for more than four times its thickness, are not valid ray paths. We left those paths uncorrected. Removing their elements from the sum, as in[9], gave lower scores (Supplementary Table S2). The delays depend on the trial pose, so the image is beamformed again for every pose that is scored. For gradient descent the whole chain, from the skull layer to the score, was written in differentiable form; the search for the fastest path is done without a gradient and the travel time is then differentiated at the path found.

### 2.8 Tests

The tests follow one line of questions. Does a single scan determine its own pose? If it does not, does a sequence with known moves do so, even when the fit is told nothing about where the cradle sits on the head? Does the fitted position describe scans that it was never shown? How many scans does that take, and how should they be spread? Could the same be had without the cradle moves? And can the fit be made cheap enough to be run before every session?

Two measures recur throughout. The first is repeatability. The same fit is run from many starting positions, and we ask how many of them end at the same place; a fit whose answer depends on where the search began has not determined the pose. The second is prediction. A home is fitted on some scans of a raster and scored on the others, and the comparison value is the same scans at the planned seat. Throughout, two poses count as the same when they lie within 2 mm and 2° of each other, with one exception that is marked where it occurs (Fig. 4). The settings of every test are given in full in Supplementary Note 3.

*One scan against a sequence.* Each scan on its own, and one home fitted to the first 20 scans of a raster, are searched from the same 13 starts. We report the share of the other ends that reach the end with the highest score. The eight scans left out of the sequence fit are scored at the fitted home.

*The score landscape.* To see what a search over one scan is facing, the home is held at the fit of all 28 scans and each scan is scored at cradle settings around its own, in steps of 1.5° of roll and 0.5 mm of slide. For each scan we report the highest point within half a cradle step of its setting. For the drawing in Fig. 3 the 28 landscapes are joined into one surface: at a dialled setting the height is the score of the scan taken there, and between settings the scores of the nearest scans are blended. The surface between the settings therefore mixes different scans and is a picture, not a measurement.

*Blind starts as the raster grows.* This is the central test. The fit is given the pattern of the raster and nothing of its position. For every k from 1 to 28, one home is fitted to the first k scans of a raster in the order in which they were taken, from 100 starts scattered up to 10 mm and 5° about the planned seat, with the bent-path correction. Each k is a test of its own and nothing is carried from one to the next. Each end is measured from the home that a grid search followed by descent gives for all 28 scans of the same raster. The end with the highest score among the 100 is the sequence fit drawn for that number of scans in Fig. 7.

*How many scans.* Random sets of 1 to 20 cradle positions, 60 sets of each size, are fitted from the planned seat alone by gradient descent without skull correction. Each fit is judged by the score of the scans left out and by its distance from the full fit of the same raster and of the other raster. To test how the scans should be spread, the same is done for every rectangle of four positions in the raster. To remove the influence of the start, single scans and random sets of five and ten scans are fitted again by a grid search followed by descent with the bent-path correction.

*Without the cradle moves.* Each scan is fitted on its own from 100 starts about its own planned position, which is the planned seat composed with the cradle move of that scan. In a second version, which is what a live system would do if it did not know the cradle, each scan starts from where the scan before it was found. To judge how firmly a fit is determined, we count the share of its 100 starts that end at the end with the highest score, and compare it with the same share for the sequence fit of the blind test.

*From how far.* Starts are placed 2 to 16 mm from the reference home and turned by the same number of degrees, in random directions, and gradient descent is compared with the step search.

All computations ran on one NVIDIA A100 (40 GB) or one NVIDIA L4 (24 GB), as stated.

## 3. Results

### 3.1 A single scan has many nearly equal best positions

We began with the simplest case: one scan and one search (further numbers for every section are in Supplementary Note 4). If a single image held enough information to place the probe, repeated searches of the same scan would end at the same pose wherever they began. They did not. From 13 starts, only about one in five of the other searches reached the best end (22%, 148 of 672 over both rasters), and the typical search ended 3 mm away from it. Nor was the best end a clear winner. In a wider search, a random start found a slightly better pose than any informed start for most scans, and the best pose found elsewhere, at least a millimetre away, scored lower by only 0.001 to 0.005. These best poses lay 3 to 5 mm from the pose that the cradle implies. A single scan does not determine its pose to better than several millimetres, and the score gives no warning of it.

The reason shows when the score is drawn over the two axes of the cradle (Fig. 3). With the home held at the fit of all 28 scans, each scan can be moved about its own dialled setting and scored there. What appears is not one peak but a hilly landscape, with the dialled settings scattered over its slopes. The scans scored about 0.3 at their own settings (0.20 to 0.42), higher at one end of the roll range than at the other. A scan seldom had its top at its own setting. The highest point within half a cradle step lay typically 3° and 1.5 mm away, and for nearly half of the scans on the very edge of that range, yet it was typically higher by less than 0.02. A search over one scan climbs to whichever of these tops is nearest. The home is a different kind of quantity. It is fitted to the mean score of all the scans, so it is the position at which the scans agree best together and not the top of any one of them.

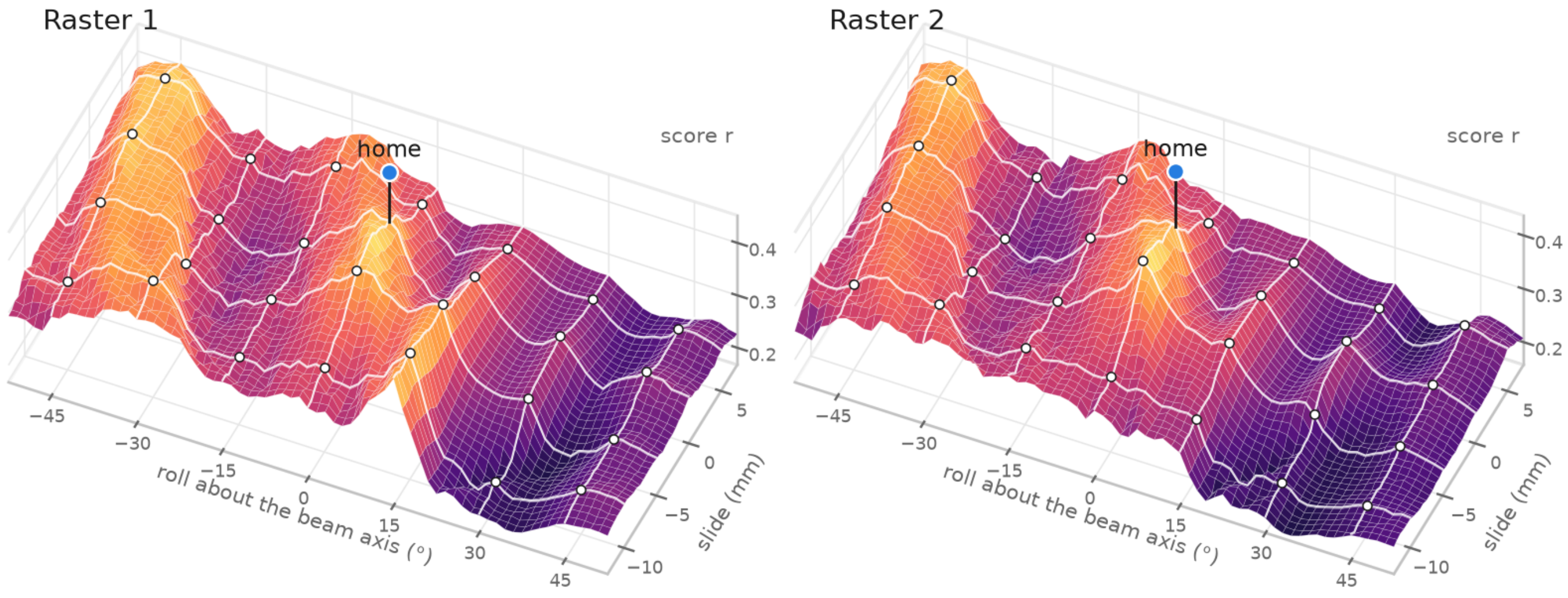

**Fig. 3 | The score over the two axes of the cradle.** Score r against roll and slide for the two rasters, with the home held at the fit of all 28 scans and the bent-path correction. White dots, the 28 dialled settings, each at the score of the scan taken there; the blue marker is the home position. White lines, the rows and columns of the raster laid on the surface. Between the dots the surface blends the scores of the neighbouring scans, so it is a qualitative picture: a measurement is one scan about its own setting. Colour follows height.

### 3.2 With the cradle moves known, blind starts end at one position

The cradle supplies what a single scan lacks, the moves between the scans. It does not say where on the head the cradle sits, and that is the question with which every session begins. We therefore posed it in its hardest form. The fit was given the pattern of the raster and nothing of its position. One hundred starts were scattered up to 10 mm and 5° about the planned seat, and for every number of scans from 1 to 28 one home was fitted to the scans taken so far, afresh each time (Fig. 4). Each end is measured from the home fitted from all 28 scans of the same raster, the 28-scan home.

With one scan the starts went their separate ways. They ended at 13 and 20 different positions in the two rasters, typically 6 mm and 8° to 9° from the 28-scan home and as far as 15 mm from it. As scans were added, the positions merged. In the first raster all 100 starts ended at one position from six scans on. In the second, two or three positions were still left at eight to ten scans, and all starts ended at one position from eleven on. From there on the result hardly depended on where the search began. At four later scan counts a few starts ended at a second position: 9 and 1 of the 100 at 25 and 27 scans in the first raster, and 3 and 20 at 20 and 21 scans in the second.

That one position was not yet the final one. After the first row of seven scans, which differ only in roll, the position on which the starts agreed still lay 5 to 6.5 mm and 5° to 6° from the 28-scan home. Each further row brought it closer: to 4 to 5.5 mm after the second, to just under 3 mm after the third, and to 1.8 and 1.3 mm and less than 2° after the fourth. The starts thus agreed with one another long before they agreed with the full fit. With up to 19 scans none ended within 2 mm and 2° of the 28-scan home. Over the last row the two rasters differed. In the second, 89% of starts ended within 2 mm and 2° of the 28-scan home at 22 scans, 66% at 23, and 93% to 100% from 24 on. In the first the share stayed between 6% and 67%, although none of its ends lay farther than 2.9 mm and 3.0° from the 28-scan home. The reason is where the line falls. Over the last row the starts of this raster ended in two clumps about 1 to 1.5 mm apart across the image plane, the direction that a set of two-dimensional scans constrains least, and the two clumps scored within 0.002 of each other. The nearer clump lay 0.4 to 1.9 mm from the 28-scan home and the farther 1.8 to 2.7 mm, so a line at 2 mm passes through the ends of one and the same fit. For this raster alone, the third row of Fig. 4 is therefore drawn at 3 mm and 3° and marked with an asterisk. At that tolerance 64% of its starts ended at the 28-scan home with 21 scans, 99% with 22 and all of them from 23 on. The skull correction mattered for this last step: before it was applied, at most 8% of the same starts lay within 2 mm and 2° at any scan count (Supplementary Fig. S1).

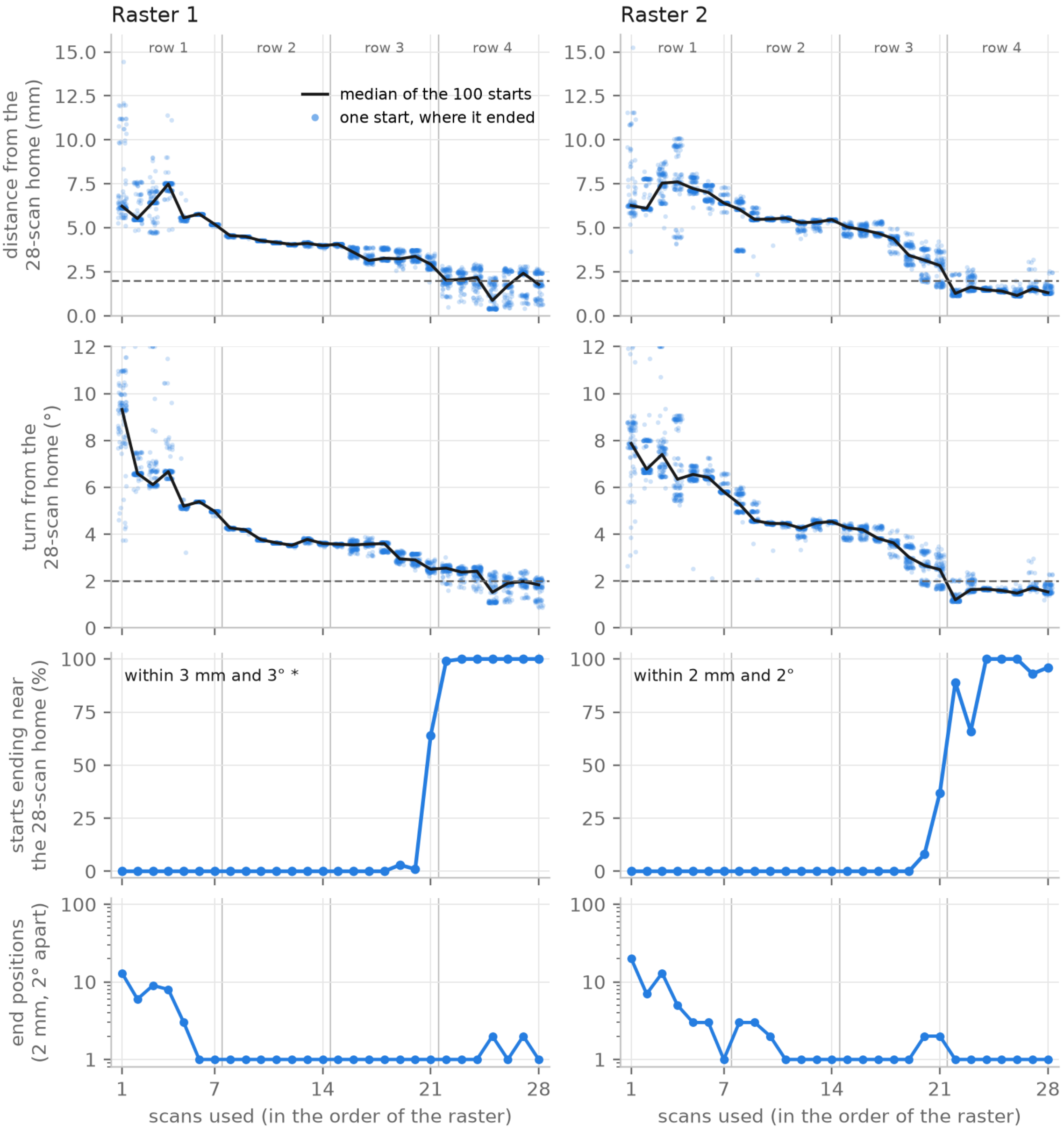

**Fig. 4 | Blind starts as the raster grows.** At every number of scans, one home is fitted to the scans taken so far from 100 random starts up to 10 mm and 5° from the planned seat, with the cradle moves given and the bent-path correction, on a 90° sector. Nothing is carried from one number of scans to the next. Top two rows, distance and turn of every end from the home fitted from all 28 scans of the same raster (points, one per start) and their median (line); the dashed lines mark 2 mm and 2°. Third row, share of starts that end within 2 mm and 2° of that home; for the first raster this row is drawn at 3 mm and 3° (*). Bottom row, number of different end positions, counting ends within 2 mm and 2° of one another as one. Vertical lines separate the four slide rows of the raster. * The ends of the first raster form two clumps about 1 to 1.5 mm apart across the image plane with nearly equal scores, one on each side of 2 mm from the 28-scan home, so the line at 2 mm would divide the ends of one fit; at 2 mm and 2° the share in this raster is 6% to 67% over the last row. Every other tolerance in this paper is 2 mm and 2°.

Two limits apply. The scans were added in the order of the raster, so the first seven differ only in roll. We did not run this test with scans spread over the rows from the start; section 3.4 does so from the planned seat. The 28-scan home was also fitted to the same scans, so agreement at the last scan counts is expected in part. The test is not fast: 100 starts at one scan count took about 80 s on the A100.

### 3.3 The fitted home predicts scans that were not used

Agreement among starts shows that a fit is determined. It does not show that the fit is right. A second check is whether the fitted home describes scans that it was never shown. We fitted one home to the first 20 scans of a raster, with the search and the 13 starts used for the single scans. The searches now agreed far more often. Without skull correction 46% of the other ends reached the best end (11 of 24), and 67% with either correction, against 22% for single scans. The eight scans left out of the fit scored $r = 0.277$ and 0.256 in the two rasters, against 0.291 and 0.266 for the scans that were used. The fitted home describes scans it has not seen almost as well as those it was fitted to.

The two rasters offer a further check, because between them the helmet was taken off and put on again and the scanner settings were changed. Their homes lay 1 to 4 mm and 1° to 3° apart, which is no more than the spread between random halves of one raster.

### 3.4 How many scans are needed

The blind test took the scans in the order of the raster and used all of them. A user at the start of a session has less and wants less: the planned seat, and as few scans as will do. How many is that?

The planned seat is a fair start but not the answer. It scored $r = 0.186$ and 0.176 over a raster, against 0.284 and 0.259 at the home fitted to all 28 scans, which lay about 1.5 mm and 5° from it. We call the difference the gain of the full fit.

We drew random sets of cradle positions, 60 of each size, and fitted each set from the planned seat (Fig. 5). Two things improved, at different speeds. The prediction improved at once: on the scans left out, a single scan already recovered about three quarters of the gain, three scans 90% and six scans 94% (Fig. 5b). The position came more slowly. With one or two scans about one fit in five ended within 2 mm and 2° of the full fit. With three it was about half, with six about two thirds, with eight three quarters, with twelve 83% to 90%, and with twenty 95% to 98% (Fig. 5a). The typical distance from the full fit fell from 3.3 mm with one scan to 1.2 mm with eight and to less than 1 mm with twenty. Four scans did slightly worse than three in both rasters; the same random sets were used for both, so the two rasters do not test this dip independently.

Does a home fitted on one raster hold for the other? The two full fits, obtained 25 minutes apart with different scanner settings, lay 1.1 mm and 0.9° apart. A home fitted to twelve scans of one raster lay within 2 mm and 2° of the full fit of the other in 88% of sets, and a home fitted to twenty in 92% to 97%.

Where the scans are taken matters as much as how many there are. We fitted every set of four positions that forms a rectangle in the raster, two rolls on each of two rows (126 rectangles). Wide rectangles, with rows 10 or 15 mm apart and rolls 45° or 60° apart, ended within 2 mm and 2° of the full fit in 17 of 21 and 11 of 21 cases, at a typical distance of about 1.5 mm, and the scans left out recovered more than 90% of the gain. All other rectangles ended within 2 mm and 2° in only 29% and 40% of cases. We chose this grouping after seeing the results. When the start was moved 5 mm and 5° away from the planned seat, the wide rectangles still ended within 2 mm and 2° in about half of the cases.

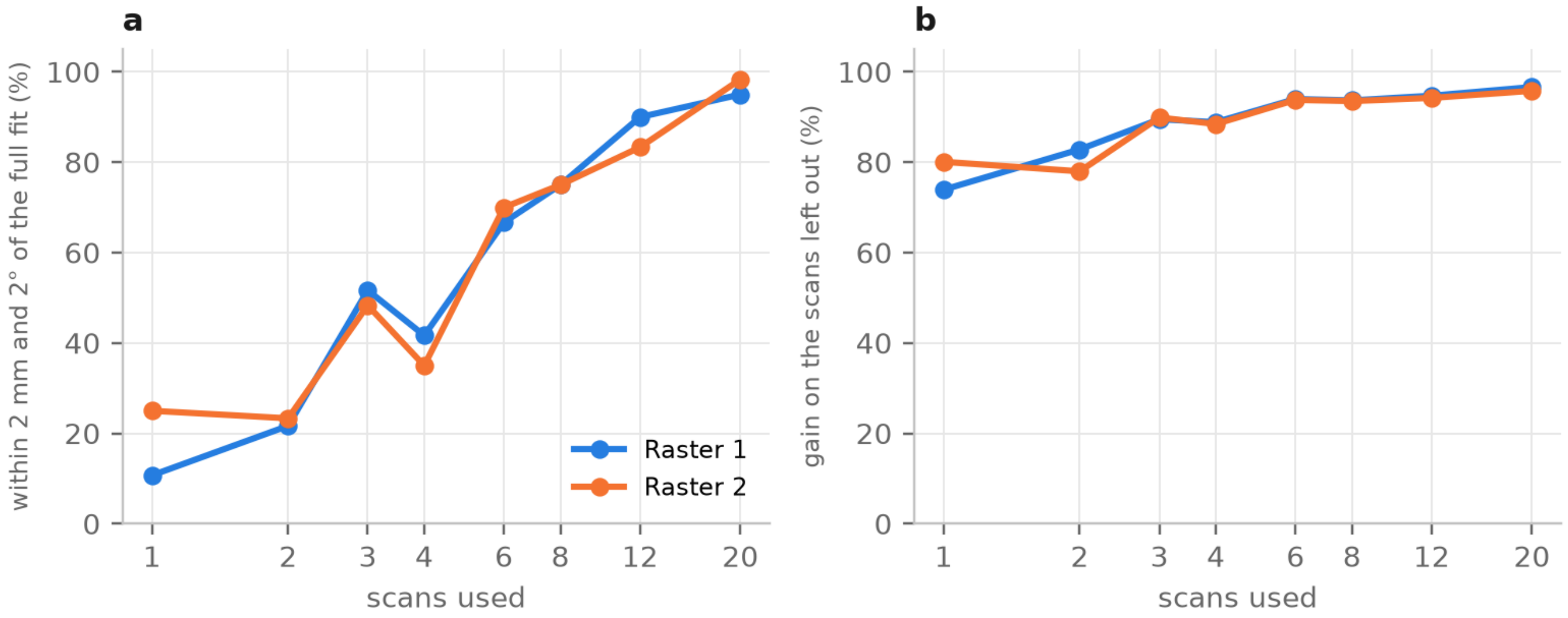

**Fig. 5 | How many scans are needed from the planned seat.** **a**, Share of fits that end within 2 mm and 2° of the fit of all 28 scans, against the number of scans used. Each point is 60 random sets of cradle positions (all 28 single scans for one scan), fitted by gradient descent from the planned seat without skull correction. **b**, Median share of the gain of the full fit that is recovered on the scans left out.

All of these fits began at the planned seat, which happened to lie within 2 mm of the full fit, so they flatter the small sets. To remove the start we repeated the comparison with the grid search followed by descent with the bent-path correction (Fig. 6). Now a home fitted from a single scan lay typically 5 mm and 5° from the 28-scan home, in some cases 16 to 20 mm away, and within 2 mm and 2° of it for only 2 of the 56 scans. Five scans halved the distance, to a median of 2.7 and 2.6 mm, and ten brought it to 1.8 mm, with about half of the sets of ten within 2 mm and 2° (10 and 8 of 20). The scatter of the single scans was of similar size along the array and across the image plane, and much smaller along the beam, where no home lay more than 2 mm from the 28-scan home.

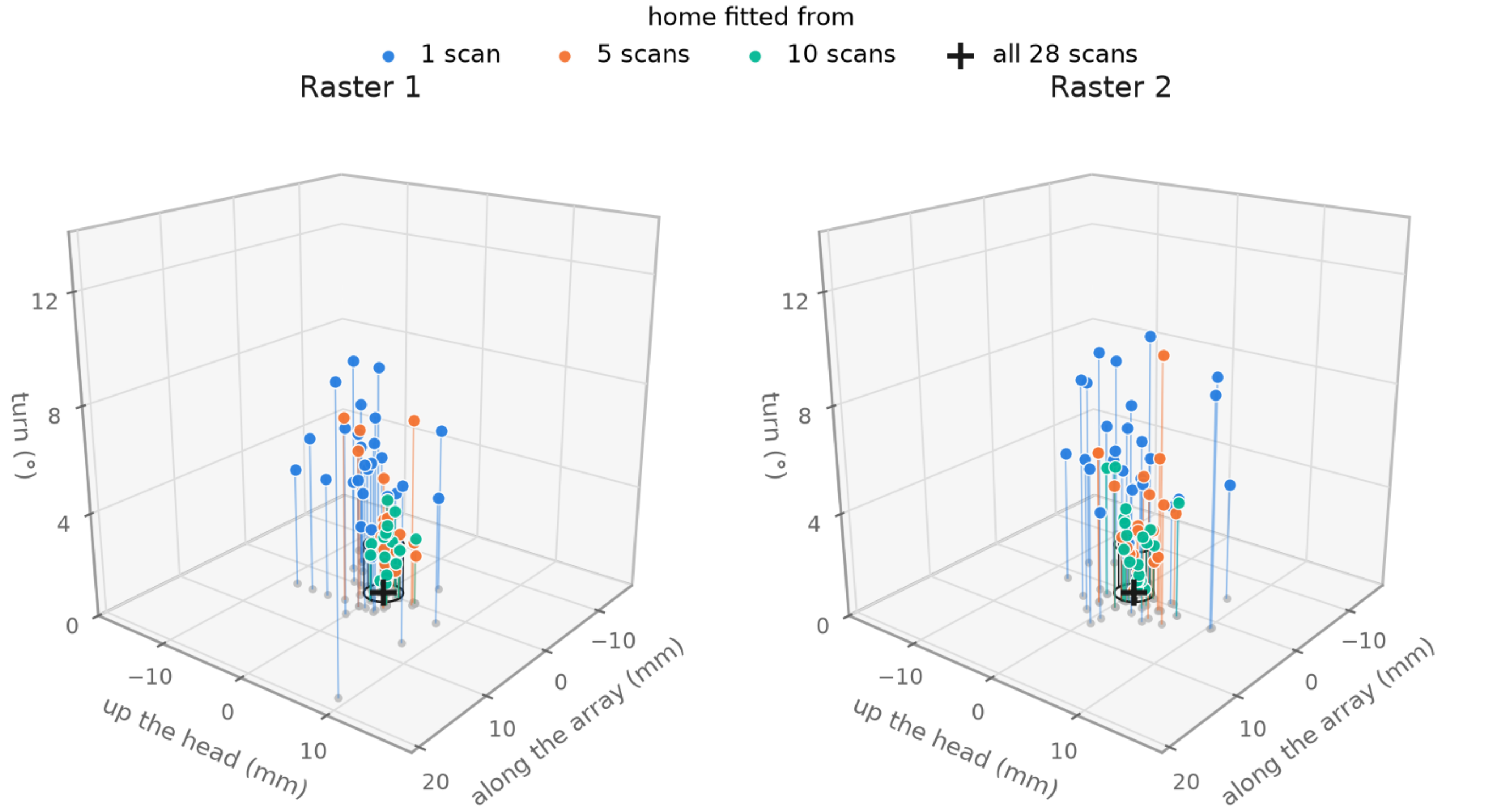

**Fig. 6 | The home converges as scans are added.** Home fitted from one scan (28 fits), from five scans and from ten scans (20 random sets each), measured from the home fitted from all 28 scans of the same raster (cross). The floor of each cube is the scalp: the position of the home along the array and up the head, across the image plane. The height is the turn of the home from the 28-scan home. A home that agrees with the 28-scan home therefore sits on the floor at the cross; the small cylinder marks 2 mm and 2°. The grey dot under each point is its shadow on the floor. Every fit is a grid search about the planned seat without correction, followed by the bent-path correction and gradient descent, on a 90° sector.

Four well-spread scans therefore bring the fit to about 1.5 mm of the full fit and recover nine tenths of its gain. Agreement within 2 mm and 2° in more than four fits out of five took twelve scans.

### 3.5 Without the cradle moves single scans scatter about their planned positions; with them the fit settles

Is it the known moves that help, or simply having more scans? To find out we took the moves away. Every scan was fitted on its own and given the best start we could offer: 100 starts about its own planned position, within a disc 1 cm across on the scalp and 5° of turn (Fig. 7, blue).

Even so, the starts of one scan did not agree. They ended at about a dozen different positions, spread over some 10° of roll and more than a centimetre along the slide. The best of them followed the cradle in roll, typically to within 4° or 5°. It did not follow it along the slide, which runs across the image plane: there it lay typically 4 mm, and up to 20 mm, from the intended row. As a full pose the best end lay about 5 mm and 7° from the planned position, and for no scan within 2 mm and 2° of it. Measured instead from the pose that the fit of all 28 scans gives the scan, the picture was the same.

The scores did not reveal any of this. The best end of a single scan scored higher than the same scan at the sequence fit in 55 of 56 cases (a mean of 0.39 and 0.35 against 0.33 and 0.30). A match of one image to the CT can be good at the wrong place.

What tells the two fits apart is not the height of the score but whether different starts reach the same position (Fig. 7, bottom). For each fit we counted the share of its 100 starts that ended within 2 mm and 2° of the end with the highest score. For a single scan this share was a median of 20% and 17%; it was below one half for 21 and 23 of the 28 scans and reached 95% for only 1 and 2. The sequence fit was as erratic while it had few scans, and then settled. In the first raster the share was 2% to 67% with one to four scans, 98% with five and 100% from six on, apart from 91% at 25 scans and 99% at 27. In the second it was 1% to 64% with one to six scans, reached 100% once at seven and fell back to 31% at eight. From nine scans on it was 98% to 100%, apart from 97% at 20 scans and 80% at 21.

The sequence fit is drawn in the same figure (orange). Here the cradle moves are given and only the home is fitted, afresh at every scan from 100 blind starts (the test of section 3.2). The roll and slide drawn for a scan are that home composed with the known move of the scan, so the zig-zag of the roll is the cradle's own; what the fit supplies is the offset from the intended line. With one to four scans the fit wandered as the single scans do. From five scans in the first raster and nine in the second it kept to within 2.6° and 1.5° of the intended roll, and through the middle of the raster to within about 1 mm of the intended row. As the upper rows were added it moved down the head, to as much as 3.9 and 3.7 mm below the intended row, and with all 28 scans it lay 1.6 and 3.5 mm below it. More scans therefore did not bring the fit closer to the plan. They brought it to the position that all scans share, which lay a few millimetres from the planned seat (section 3.2).

A live system without the cradle would be worse off still. It would not have the planned position of each scan, only the place where it found the scan before. Started there, the single-scan fit lost the cradle within a few scans (not drawn). Its roll crept by 2° to 5° per scan and stayed near −40°, close to the roll of the first scan, while the cradle moved in steps of 15°. It lay within one cradle step of the true cradle position for 3 and 4 of the 28 scans, and still reported $r \geq 0.32$, the level our live display treats as a good registration, for 15 and 11. A grid search about the intended pose of each scan gave the same picture as the 100 starts.

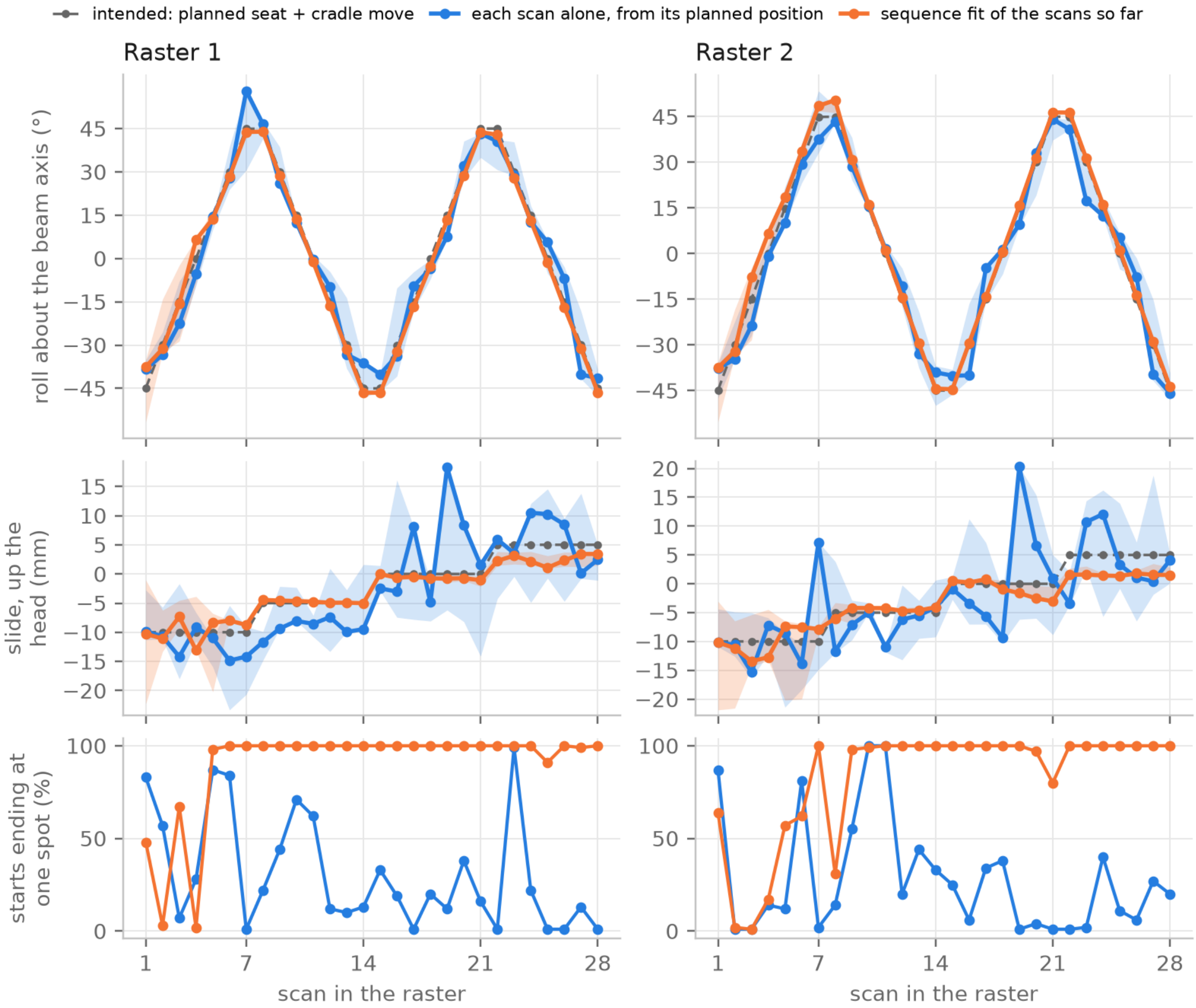

**Fig. 7 | Single scans scatter about their planned positions; the sequence fit settles.** The two rasters scan by scan, on a 90° sector. Grey, the intended pose of each scan: the planned seat composed with the cradle move. Blue, each scan fitted on its own from 100 starts within 5 mm and 5° of its own planned position. Orange, the sequence fit: one home fitted to the scans taken so far with the cradle moves given, composed with the move of the newest scan. The fit is made afresh at every scan from 100 blind starts, with nothing carried over from the scan before. For both fits the line is the end with the highest score and the band the range of all 100 ends. All are measured from the planned seat. Top, roll of the probe about the beam axis. Middle, position along the slide of the cradle, which runs across the image plane; positive is towards the top of the head. Bottom, share of the 100 starts of each fit that end within 2 mm and 2° of the end with the highest score.

### 3.6 Gradient descent reaches the same position on a small GPU

A registration that is to be run before every session has to be cheap. The grid searches above score a hundred thousand homes and were run on a large GPU. We therefore asked whether gradient descent on a smoothed form of the score finds the same place. It did. Gradient descent and the step search ended at the same maximum, and on the scans not used in the fit they scored the same (0.278 and 0.255 against 0.277 and 0.256). If anything gradient descent ended more tightly: 18 of 26 of its ends lay within 2 mm and 2° of the best, against 13 of 26 for the step search.

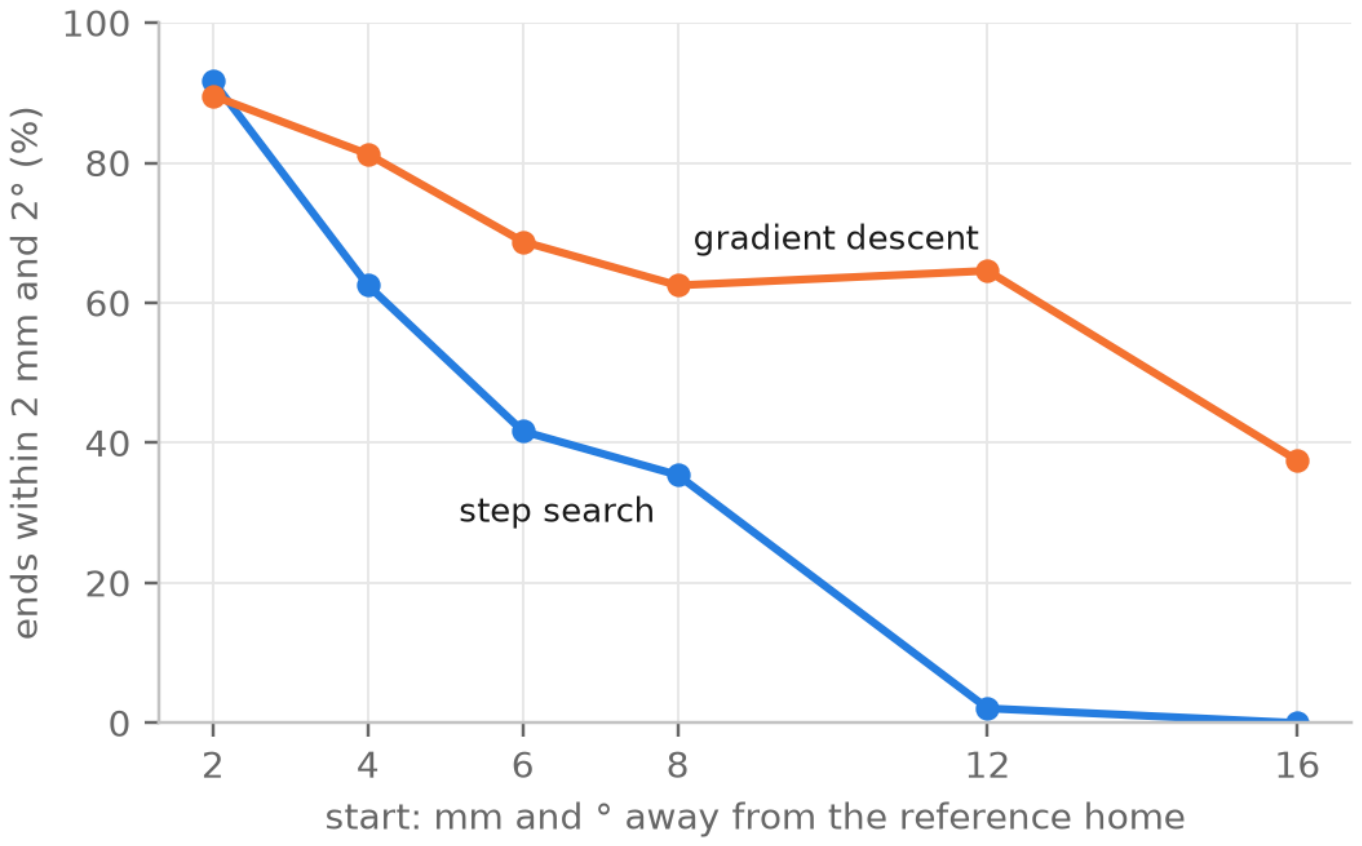

**Fig. 8 | Gradient descent returns from farther away.** Share of fits of 20 scans that end within 2 mm and 2° of the reference home, against the distance and turn of the start from it. Each point is 48 starts in random directions (24 per raster), without skull correction.

Its real advantage is reach. From starts 4 mm and 4° away, gradient descent returned to within 2 mm and 2° of the reference home in 81% of trials and the step search in 62%. From 8 mm the shares were 62% and 35%, and from 12 mm, where the step search had all but failed (2%), gradient descent still returned in 65% (Fig. 8). A fit of 20 scans took 1.5 to 1.9 s by gradient descent on either GPU (Supplementary Table S3).

Why does a gradient help here, when one scan has so many tops? Because the scans agree where it matters. At four test homes the gradient of most scans (15 to 19 of the 20) pointed to the same side as the average of all 20, and the average kept about half the size of a single scan's gradient, where scans pulling at random would leave about a fifth. About half of each scan's pull is shared, and the rest cancels in the average.

### 3.7 What the display showed

In the end the registration serves an operator, who sees it as a picture. The registered pose drives a display that shows the probe, the planned seat and the image plane on the participant's cortex (Fig. 9). Replayed with the sequence fit on a 90° sector, the home settled within the first five scans and then moved by a median of 0.3 to 0.4 mm per scan; it lay 0.6 to 2.4 mm from the planned seat throughout, and the probe on the display followed the cradle. Replayed without the cradle moves, the display lags behind the cradle and reports a good registration at wrong positions (section 3.5).

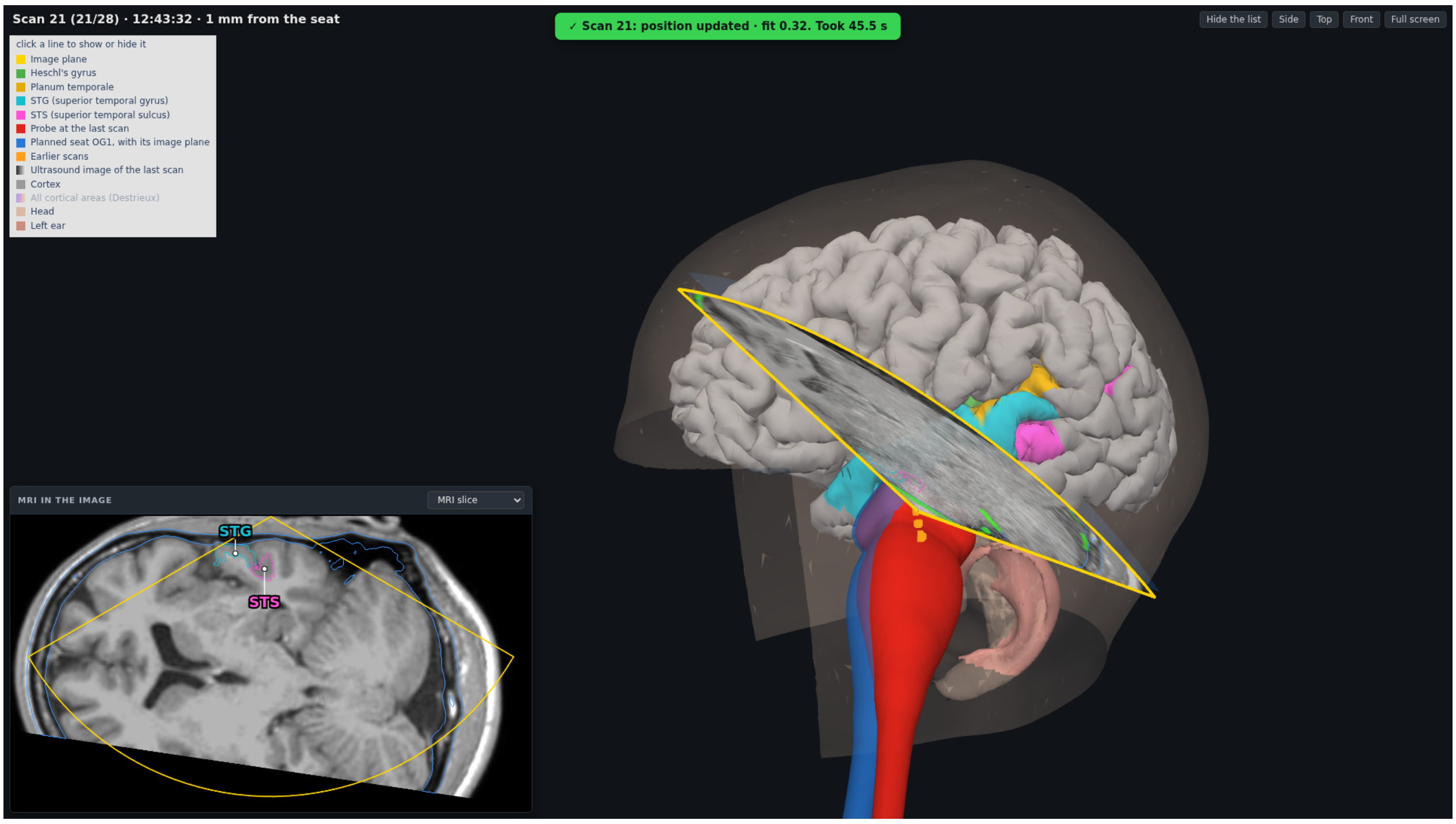

**Fig. 9 | The display.** The first raster replayed with the sequence fit, at scan 21. The registered probe (red), the planned seat (blue) and the image plane (yellow outline) with the ultrasound image of the scan are shown on the participant's cortex; orange points mark the probe at earlier scans. Inset, the section of the participant's MRI in the registered plane.

# 4. Discussion

## 4.1 Known motion makes the registration dependable

We set out to learn whether a probe on an intact head can be told where it is. One scan of the skull through the temple could not tell it. Its match to the CT had many maxima of nearly the same height, several millimetres apart, and the best of them was not the pose that the cradle implied. A sequence of scans with known moves between them behaved differently. A fit that was given the moves but not the position ended at one position from 100 starts spread over a centimetre once six to eleven scans were in, with a few starts astray at four later scan counts, and the fitted position predicted scans that were not used. We regard the known relative motion, and not the number of scans as such, as the source of this gain. The fit that was given the same scans without the moves lost the probe within a few steps.

That result also carries a warning for live use. The match was high at wrong positions about as often as at right ones. A threshold on the score of the current scan is therefore not a test of whether the registration is correct, and a display that reports success on that basis will mislead the operator. The sequence score, and the agreement of repeated fits, are better indicators.

## 4.2 What the experiment does not show

The experiment provided no independent measurement of the pose. Repeatability and prediction of unused scans show that the fit is stable and that it describes the data, not that it is correct in the head. A systematic error shared by all scans, such as a wrong speed of sound in the scalp or an error in the alignment of CT and MRI, would go undetected. The cradle model was chosen with the same recordings, including the direction of the slide. The side videos confirm the order of the dialled positions but have not been used to measure the moves. In the blind test the fitted position moved by 4 to 6 mm between the first row and the full raster (section 3.2), and we did not test there whether scans spread over the rows from the start would shorten this. One participant, one seat and one day were studied. The helmet was taken off and refitted between the two rasters, and their fitted homes still agree within 1 to 4 mm and 1° to 3°. This is one refit of one helmet, and the scanner settings changed at the same time.

The score itself is modest, r of 0.25 to 0.33 on the full sector. The fit is carried by the far wall of the skull, where r reaches 0.35 to 0.42. The middle depths echo brightly from the skull base and from soft tissue that the CT prediction does not contain, and contribute nothing. A prediction that included those structures would raise the score and might sharpen the maximum.

## 4.3 Towards real-time guidance

Without skull correction the sequence fit takes under two seconds on an L4 and is within reach of a live system: the operator would take three or four scans at cradle positions chosen in advance and be told where the probe is before the functional run begins. Gradient descent makes this possible without the dense grid that we used on an A100, and tolerates a starting error of a centimetre. With the bent-path correction in the fit the same computation takes half a minute to two minutes, which is acceptable once before a run but not between scans (Supplementary Table S3); a dedicated gradient routine could shorten it.

A thin imaging plane is among the main obstacles to recording a chosen cortical area through the skull, and with it to an ultrasound-based brain–computer interface[3]. The cradle converts a problem that one image cannot solve into one that a few images can. The next steps are an independent measurement of the probe pose, by optical tracking of the helmet and cradle, more participants and seats, and a functional recording made at a position found in this way.

## Data availability

The ultrasound recordings that support the findings of this study are available from the corresponding author upon reasonable request. The participant's CT and MRI scans are not publicly available, to protect the participant's privacy.

## Code availability

The registration and analysis code is available from the corresponding author upon reasonable request.

## References

1. Norman, S. L. et al. Single-trial decoding of movement intentions using functional ultrasound neuroimaging. *Neuron* **109**, 1554–1566.e4 (2021).
2. Griggs, W. S. et al. Decoding motor plans using a closed-loop ultrasonic brain–machine interface. *Nat. Neurosci.* **27**, 196–207 (2024).
3. Shalev, O. Simulated transcranial ultrasound of human language cortex: verifying heard speech needs far less data and signal than decoding it. Preprint at https://arxiv.org/abs/2610.33093 (2026).
4. Imbault, M. et al. Intraoperative functional ultrasound imaging of human brain activity. *Sci. Rep.* **7**, 7304 (2017).
5. Rabut, C. et al. Functional ultrasound imaging of human brain activity through an acoustically transparent cranial window. *Sci. Transl. Med.* **16**, eadj3143 (2024).
6. Soloukey, S. et al. Mobile human brain imaging using functional ultrasound. *Sci. Adv.* **11**, eadu9133 (2025).
7. Demené, C. et al. Transcranial ultrafast ultrasound localization microscopy of brain vasculature in patients. *Nat. Biomed. Eng.* **5**, 219–228 (2021).
8. Vienneau, E. P. et al. Towards transcranial functional ultrasound imaging through the adult skull. *IEEE Trans. Biomed. Eng.* https://doi.org/10.1109/tbme.2026.3680008 (2026).
9. Lindsey, B. D. & Smith, S. W. Refraction correction in 3D transcranial ultrasound imaging. *Ultrason. Imaging* **36**, 35–54 (2014).
10. Mozaffarzadeh, M. et al. Refraction-corrected transcranial ultrasound imaging through the human temporal window using a single probe. *IEEE Trans. Ultrason. Ferroelectr. Freq. Control* **69**, 1191–1203 (2022).

# Supplementary Information

**2.5D registration for functional ultrasound brain–computer interfaces: a novel, computationally feasible approach towards reliable and consistent functional recording**

Values are given for the first and second raster, separated by a slash.

## Supplementary Fig. S1 Blind starts with and without the bent-path correction

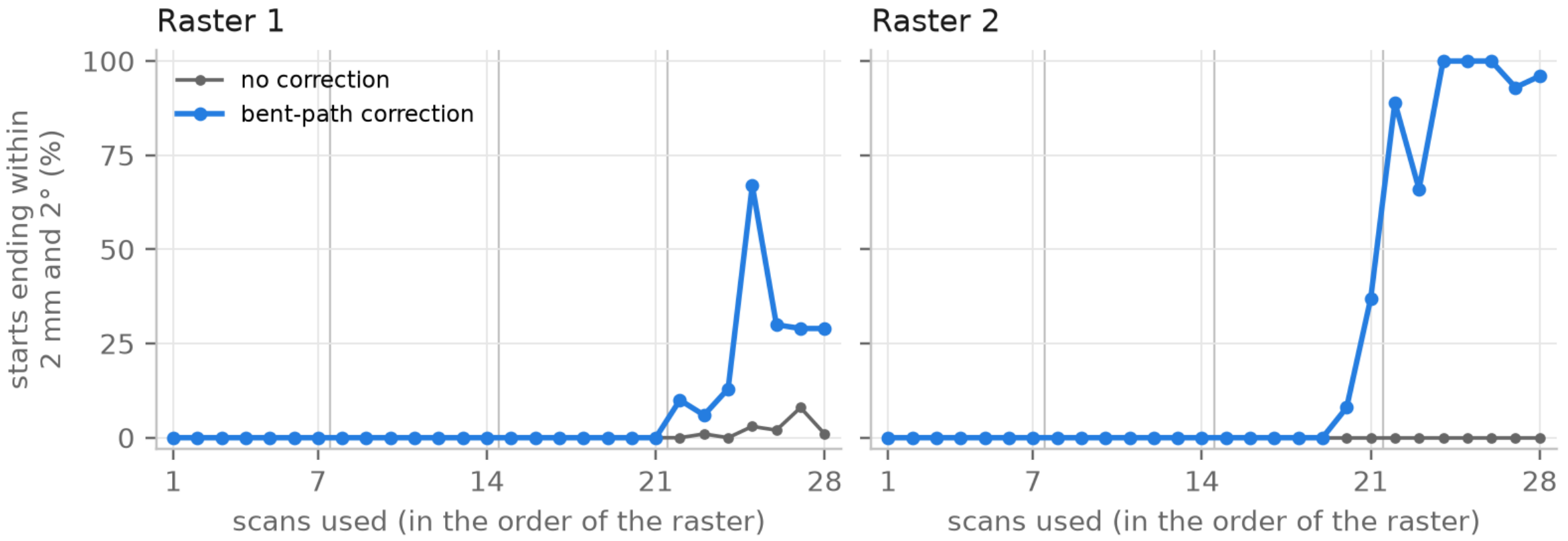

Share of the 100 blind starts of Fig. 4 that end within 2 mm and 2° of the home fitted from all 28 scans, against the number of scans used. Blue, the ends of the fit with the bent-path correction, as in Fig. 4. Grey, the same starts at the end of the descent on the uncorrected images, before any correction. The home they are measured from was itself fitted with the correction. From 22 scans on the corrected ends reach it for 6–67% / 66–100% of starts and the uncorrected ends for 0–8% / 0%.

## Supplementary Note 1 The cradle model was chosen from the recordings

The sequence fit needs the move of the cradle between any two positions. We did not measure these moves on the bench. We compared a small set of candidate models by the sequence score, with all homes on a grid about the planned seat (section 2.6).

*Direction of the slide.* With the slide in the direction assumed during the session, the sequence score at its best home was $r = 0.191$ / 0.180. With the slide reversed it was 0.221 / 0.220. The same scans assigned to the cradle positions in random orders gave $0.156 \pm 0.009$ / $0.139 \pm 0.009$ (mean and s.d. of 300 orders). All analyses use the reversed direction. It places the first row scanned lowest on the head and the last row highest, which is the order in which the operator moved the cradle.

*Size of the steps.* A roll of 15° per notch about the beam axis through the centre of the probe face fitted best, with the sign as assumed. For the slide, 2.5 to 3 mm per row along a straight line and 4 to 5 mm per row along an arc of radius 110 to 150 mm fitted equally well; a straight 5 mm fitted worse. We used 5 mm on an arc of radius 130 mm, which agrees with the 5 mm detents of the cradle on a curved scalp. The choice between the two was not settled by the data.

*Each scan placed in the pattern.* With the home fixed, each scan was scored at every cradle position of a fine lattice (slide −15 to 15 mm, roll −60° to 60°). After the mean of the raster was removed from the scans and from the predictions, the best position of a scan lay within one step (5 mm, 15°) of its dialled position for 82% / 86% of scans, also when the scan was left out of the fit of the home. Without that subtraction single scans were placed poorly.

*Scans not used.* A home fitted on five or six positions spread over the raster predicted the remaining scans as well as a home fitted on 14 to 20 ($r = 0.22$ to 0.24, against 0.11 to 0.14 at wrong cradle positions). A second pass over 14 positions of the first raster, not used for the home, scored 0.268 against 0.271 for the first pass.

## Supplementary Table S1 Acquisition

| Scanner | GE Venue Fit |
| --- | --- |
| **Probe** | M5Sc-D phased array, 80 elements, pitch 0.27 mm, aperture 21.6 mm |
| **Transmit** | focused, 2.18 MHz, two cycles, focus 136 mm, three firings per line |
| **Sector** | 129 lines over 119.8°, depth 151 mm |
| **Data** | complex baseband per element, 5.56 MHz sampling, demodulated at 2.0 MHz |
| **Rasters** | 28 positions each (4 rows of 5 mm × 7 rolls of 15°), about 10 s per position; 12:40–12:44 and 13:09–13:11 on 12 December 2026 |

## Supplementary Table S2 Skull correction, single scans, each method at its own best pose

Corrected minus uncorrected score, mean of the 28 scans of each raster.

| Lines kept | Uncorrected r | Straight line, 3,000 m/s | Bent path, 2,500 m/s, steep paths dropped | Bent path, 2,500 m/s, steep paths uncorrected | Bent path, 3,000 m/s, steep paths uncorrected |
| --- | --- | --- | --- | --- | --- |
| ±60° (all 129) | 0.316 / 0.292 | −0.026 / −0.031 | −0.043 / −0.045 | +0.010 / +0.006 | +0.017 / +0.011 |
| ±45° (97) | 0.370 / 0.333 | −0.024 / −0.020 | −0.039 / −0.042 | +0.007 / +0.007 | +0.016 / +0.017 |
| ±30° (65) | 0.388 / 0.337 | +0.002 / +0.003 | −0.003 / −0.004 | +0.012 / +0.010 | +0.017 / +0.018 |
| ±20° (43) | 0.388 / 0.337 | +0.017 / +0.025 | +0.021 / +0.021 | +0.023 / +0.025 | +0.025 / +0.027 |

Standard errors over the 28 scans are 0.002 to 0.007. At the pose implied by the cradle, with no search, the straight-line correction changed the score by −0.070 / −0.059 on the full sector and the bent-path correction at 3,000 m/s by −0.004 / −0.000. The gain of the bent-path correction appears at a pose about 2 mm from the best uncorrected pose.

Share of receive paths beyond the critical angle or running along the layer, by the angle of the line from the axis: at 2,500 m/s, 1% (0–20°), 18% (20–30°), 52% (30–45°), 87% (45–60°); at 3,000 m/s, 5%, 31%, 66%, 88%.

## Supplementary Table S3 Time for one sequence fit of 20 scans

| | A100, idle | L4, idle |
| --- | --- | --- |
| No correction, step search | 0.3–0.6 s | 0.3–0.6 s |
| No correction, gradient descent | 1.5–1.9 s | 1.5–1.9 s |
| Bent path, step search | 27–42 s | 39–61 s |
| Bent path, gradient descent | 120 s | 145–148 s |

With the bent-path correction one scan at one pose takes 10 ms (A100) or 15 ms (L4), because the image is beamformed again for every pose.

## Supplementary Note 2 The gradient

The smoothed score of section 2.6 was checked against measured slopes of the same score: the cosine between the two gradients was 0.86 at two test homes with the bent-path correction. A smooth version of the critical-angle rule made the agreement worse (0.0 to 0.7) and was not used.

## Supplementary Note 3 Settings of the tests

This note gives the settings of the tests of section 2.8 in full.

*One scan against a sequence.* The search is the step search without skull correction, run from 13 starts: the planned seat and the same seat displaced by 3 mm and 3° in random directions. The share reported is that of the 12 other ends that lie within 2 mm and 2° of the end with the highest score. The wider search of single scans in section 3.1 used 29 starts per scan.

*Score landscape.* Each cradle setting is turned into a pose by the cradle model. The scan is beamformed once, with the bent-path correction of its own dialled setting, and only the prediction from the CT moves. The highest point is sought within half a cradle step of the setting (7.5° and 2.5 mm). Between settings the scores of the up to four nearest scans are blended linearly.

*Grid, then descent.* A search with no starting point, on a 90° sector. All homes of a grid about the planned seat are scored without correction: ±16 mm in 2 mm steps in the two directions on the scalp and ±6° in 2° steps about three axes, 99,127 homes. The 60 best are scored again with the bent-path correction, the image beamformed anew for every home and scan, and gradient descent with the correction is run from the best of them; its end is kept if it scores higher than its start. This is done for all 28 scans of a raster, for every single scan, and for 20 random sets of five and of ten scans.

*Blind starts as the raster grows.* On a 90° sector. The 100 starts are the same for every number of scans: the planned seat moved by up to 10 mm in a random direction on the scalp, uniformly over the disc, and turned by up to 5° about a random axis. The starts lay 0.7 to 14 mm from the home fitted from all 28 scans (median 7.4 / 7.7 mm). All starts descend together, first on the uncorrected images. Ends that lie within 1 mm and 1° of one another then form a group, the scans are beamformed once with the bent-path correction at the best-scoring end of the group, and every start continues its descent against the images of its group. Grouping and descent are repeated until no group needs new images, or six times; that limit was reached with one to four scans in both rasters and with 21, 25 and 26 scans in the first. Each end is measured from the home that the grid search followed by descent gives for all 28 scans of the same raster, by the distance between the probe centres and the full rotation between the two poses. Two poses count as the same within 2 mm and 2°.

*How many scans.* For $N = 1, 2, 3, 4, 6, 8, 12$ and $20$, 60 random sets of $N$ cradle positions (all 28 for $N = 1$) are fitted from the planned seat alone by gradient descent without skull correction. The full fit is the best of 13 fits to all 28 scans of the same raster. The rectangles are all sets of four positions with two rolls on each of two rows, at every place where they fit in the raster (126), fitted from the planned seat and from the seat displaced by 5 mm and 5° in random directions.

*Without the cradle moves.* The search and the correction are those of the blind test. The 100 starts of a scan are its planned pose moved by up to 5 mm in a random direction on the scalp, uniformly over a disc 1 cm across, and turned by up to 5° about a random axis. In the version that follows the scan before, the first scan starts from its planned position. In a third version each scan is searched on a grid of the same extent about its own intended pose; the 200 best poses are scored again with the bent-path correction and gradient descent is run from the best three that are at least 4 mm or 4° apart. The share of starts that end at one position is counted within 2 mm and 2° of the end with the highest score, by the distance between the probe centres and the full rotation between the poses. For the sequence fit these are the poses of the newest scan.

*From how far.* 24 starts per distance and raster, without skull correction, on fits of 20 scans.

## Supplementary Note 4 Further numbers for the Results

The Results give the main numbers. The remaining ones are collected here by section.

*Section 3.1.* From 29 starts per scan, the search found a slightly better pose from a random start than from any informed start in 21 to 26 of the 28 scans of a raster, and only one or two of the 29 searches ended within 1 mm of the best. From 13 starts the median end lay 3.1 mm from the best end. On the score landscape, the scans scored a mean of 0.33 / 0.29 at their dialled settings, from 0.21 to 0.42 / 0.20 to 0.42. Scans at a roll of −45° scored highest (mean 0.39 / 0.36) and scans at +30° and +45° lowest (0.26 / 0.23). The highest point within half a cradle step lay a median of 3.0° and 1.5 mm from the dialled setting in both rasters, on the edge of that range for 12 of the 28 scans, and was higher than the score at the setting by a median of 0.016 / 0.017.

*Section 3.2.* With one scan the 100 starts ended at 13 / 20 different positions, at a median of 6.2 / 6.3 mm and 9.3° / 7.9° from the 28-scan home and as far as 14 / 15 mm from it. The position on which the starts agreed lay a median of 5.2 / 6.4 mm and 5.0° / 5.8° from the 28-scan home after the first row, 4.0 / 5.5 mm and 3.6° / 4.5° after the second, 2.9 / 2.8 mm and 2.5° after the third, and 1.8 / 1.3 mm and 1.8° / 1.5° after the fourth. Number of end positions, counting ends within 2 mm and 2° of one another as one: in the first raster 13, 6, 9, 8 and 3 with one to five scans and one from six on, except two at 25 and 27 scans (the larger group held 91 and 99 starts); in the second raster 20, 7, 13, 5, 3, 3, 1, 3, 3 and 2 with one to ten scans and one from eleven on, except two at 20 and 21 scans (the larger group held 97 and 80 starts). Share of starts that ended within 2 mm and 2° of the 28-scan home with 20 to 28 scans: 0, 0, 10, 6, 13, 67, 30, 29 and 29% in the first raster and 8, 37, 89, 66, 100, 100, 100, 93 and 96% in the second; with fewer scans it was 0%. Over the last row the farthest end lay 2.9 mm and 3.0° / 3.2 mm and 2.9° from the 28-scan home. At the end of the descent on the uncorrected images, before any correction, the share was at most 8% / 0% at any scan count. The 28 fits of a raster took 38 / 40 minutes on the A100 with both rasters running.

*Section 3.3.* For the home fitted to the first 20 scans, the median end was 1.0 to 2.3 mm from the best end; with either skull correction 16 of 24 other ends lay within 2 mm and 2° of it.

*Section 3.4.* The home fitted to all 28 scans lay 1.4 / 1.7 mm and 4.6° / 4.8° from the planned seat. Share of random sets that ended within 2 mm and 2° of the full fit: one scan 11% / 25%; two 22% / 23%; three 52% / 48%; four 42% / 35%; six 67% / 70%; eight 75% / 75%; twelve 90% / 83%; twenty 95% / 98%. The median distance from the full fit was 0.5 to 0.8 mm with twenty scans. The scans left out recovered 74% / 80% of the gain with one scan. A home fitted to twenty scans of one raster lay within 2 mm and 2° of the full fit of the other in 97% / 92% of sets. Wide rectangles ended at a median of 1.3 / 1.6 mm from the full fit, and the scans left out recovered 94% / 91% of the gain; all other rectangles ended at a median of 2.2 / 1.8 mm. From the start displaced by 5 mm and 5°, wide rectangles ended within 2 mm and 2° in 50% / 52% of cases. With the grid search followed by descent, a home fitted from a single scan lay a median of 4.8 mm and 5.0° / 4.8 mm and 5.4° from the 28-scan home, as far as 20 / 16 mm away, and within 2 mm and 2° of it for 2 / 0 of the 28 scans; sets of five scans lay within 2 mm and 2° in 6 / 4 of 20 sets.

*Section 3.5.* The 100 starts of a single scan ended at a median of 12 different positions in both rasters (3 to 50 / 2 to 35), spread over a median of 10° / 12° in roll and 11 / 12 mm along the slide. The end with the highest score lay a median of 3.8° / 4.6° from the intended roll and at most 13°, and a median of 3.9 / 3.6 mm and up to 18 / 20 mm from the intended row. As a full pose it lay a median of 5.1 / 5.0 mm and 6.8° / 7.2° from the planned position, and within one cradle step (5 mm and 15°) of it for 13 / 14 of the 28 scans. From the pose that the fit of all 28 scans gives the scan, it lay a median of 5.0 / 5.4 mm and 5.6° / 6.6°, and within 2 mm and 2° for none. It scored higher than the same scan at the sequence fit in 27 / 28 of 28 cases. For the sequence fit with one to four scans, the 100 starts ended up to 26° apart in roll and 21 mm apart along the slide, and the best end lay up to 7.4° and 3.4 mm from the intended pose. Along the slide the fit lay within 1.1 mm of the intended row from 8 to 21 scans in the first raster and within 0.9 mm from 9 to 18 scans in the second. With the grid search about the intended pose of each scan, the poses of the first raster lay a median of 5.4 mm and 6.0° from those of the 28-scan fit, and none within 2 mm and 2°.

*Section 3.6.* The farthest end of gradient descent was 2.3 / 1.3 mm from the best, against 4.0 / 2.6 mm for the step search. At the four test homes the gradient of each scan pointed to the same side as the average of all 20 for 19, 15, 19 and 19 scans, and the average had about half the size of a single scan's gradient, where a random set would give 0.22. A fit of 20 scans took 0.3 to 0.6 s by step search (Supplementary Table S3).